\documentclass{ifacconf}

\usepackage{graphicx}      
\usepackage{natbib}        
\usepackage{url}
\usepackage{amssymb}
\usepackage{amsmath}
\usepackage{subfig}
\usepackage{textcomp}
\usepackage{comment}
\usepackage{optidef}
\usepackage{color}
\usepackage{booktabs}
\usepackage{multicol}
\usepackage{stfloats}       

\begin{document}
\begin{frontmatter}

\title{Transport-Aware Digital-Model based Distributed Control Approach for Job Shops with Autonomous Vehicles\thanksref{footnoteinfo}} 

\thanks[footnoteinfo]{This work was supported by the EUREKA ITEA4 ArtWork - The Smart and Connected Worker.}

\author[First]{Sabino Francesco Roselli} 
\author[Second]{Andrea Somma} 
\author[Second]{Alberto Petrillo}
\author[Second]{Stefania Santini}
\author[Second]{Teresa Murino}

\address[First]{Chalmers University of Technology, Göteborg, Sweden (e-mail:rsabino@chalmers.se).}
\address[Second]{University of Naples Federico II, Naples, 80125, Italy (e-mail: \{andrea.somma, alberto.petrillo, stefania.santini, murino\}@unina.it )}

\begin{abstract}
In flexible manufacturing systems served by mobile vehicles, transport delays and congestion affect production scheduling. This paper extends the digital-model-driven Distributed Control Approach (DCA) for multi-job-shop scheduling to include autonomous vehicles transportation, whose collision-free paths are planned by an anytime multi-agent path finding algorithm, i.e. Anytime-Optimal Continuous-time Conflict-Based Search (AOC-CBS). The extended DCA-TA approach optimizes operations assignment based on machine load, as well as availability and location of vehicles for the transport. In simulation on two instances, DCA-TA reduces the makespan of DCA up to 11\% when the fleet is the bottleneck, while deciding in about 0.1\,s per batch.
\end{abstract}


\end{frontmatter}

\section{Introduction}
The growing demand for product customization and the increasing variability of production requirements are leading manufacturing systems towards flexible and reconfigurable architectures \citep{weckenborg2024flexibility}.
In this context, the ability to efficiently allocate production resources and adapt scheduling decisions to changing operating conditions plays a key role in maintaining a high operational efficiency \citep{chorghe2025smart}.
Flexible manufacturing systems offer the possibility of processing different types of products using the same production resources, while adapting production activities to changing market demands \citep{scrimieri2023integrated}.
Production scheduling represents a key lever for addressing these challenges. In particular, solving the Job Shop Scheduling Problem (JSP) and its extension, the Flexible Job Shop Scheduling Problem (FJSP), which allows operations to be processed on alternative machines, makes it possible to address production planning challenges by efficiently allocating resources and optimizing the sequence of manufacturing operations \citep{dauzere2024flexible}.
While centralized optimization approaches can provide effective solutions when production requirements are known in advance, their application becomes more challenging in dynamic manufacturing environments, where new orders may be received during the ongoing production \citep{caiazzo2026digital}. Under these conditions, scheduling decisions must be adapted according to the current state of the system. Distributed control architectures represent an alternative to centralized approaches, allowing different production agents to be part of the decision-making process without requiring the reoptimization of the whole production \citep{didden2023decentralized}.
Alongside the evolution of production control architectures, Autonomous Vehicles (AVs) are increasingly being employed to automate material handling activities within manufacturing plants \citep{berterottiere2026minimizing}. Compared with conventional material handling systems based on fixed transportation infrastructure, AVs offer a high level of flexibility in moving parts between production stations. Their integration, however, introduces additional constraints such as vehicle availability, stochastic transportation times, and the coordination of vehicles operating in shared environments \citep{jefroy2024}.
Although several studies have investigated the integration of production scheduling and AVs transportation \citep{gao2024framework,sanogo2026transitioning}, the effectiveness of a scheduling strategy may vary depending on the operating conditions of the manufacturing system. In particular, AVs fleet capacity and the spatial distribution of machines can influence the importance of production and transportation decisions. Understanding these interactions is essential to determine under which conditions incorporating transportation-related information into production scheduling leads to meaningful performance improvements.
Similarly to production scheduling, decentralized and distributed control approaches are also being investigated in the field of AVs fleet management to improve the allocation and scheduling of material handling tasks, allowing AVs to cooperate and adapt their decisions to changing operating conditions \citep{popper2021simultaneous,de2022decentral}. These developments can allow the integration of distributed production
control with distributed fleet management strategies, with the aim of an interconnected and coordinated manufacturing system in which production and transportation resources cooperate towards common objectives. Based on these considerations, this work extends the Distributed Control Approach (DCA) proposed in \cite{caiazzo2026digital} for the Multi-Job-Shop Scheduling Problem (MJSSP) to manufacturing systems in which material handling activities are performed by a fleet of AVs and vehicles movements are coordinated through a collision-free path planning mechanism based on the state-of-the-art anytime algorithm AOC-CBS \citep{combrink2026aoc}.\\
The main contributions of this work are threefold: (i) the extension of the DCA to manufacturing systems with transport vehicles material handling, integrating a fleet management and collision-free path planning; (ii) the formulation of a transport-aware DCA (DCA-TA), accounting for machine workloads and transportation requirements in machine assignment decisions; and (iii) the experimental investigation of the impact of fleet size and machine layout on scheduling performance, through comparison with alternative online and offline scheduling policies.

\section{Related works}
Distributed control architectures have been investigated in order to improve the responsiveness of production scheduling in dynamic manufacturing environments.
\citet{antons2022distributing} investigated
the distribution of decision-making authority among production entities, discussing the role of autonomy in production planning and control. The influence of manufacturing system architecture
on the effectiveness of distributed control strategies was further explored in \citet{antons2024designing}, where a multi-agent discrete-event simulation compares a centralized MILP-based optimization with distributed decision-making approaches under different manufacturing network configurations.
From an optimization-based perspective, \citet{somma2024verification} investigated the effectiveness of distributed control for the Multi-Job-Shop Assignment Problem through a digital model-based approach, considering makespan and work-in-progress as performance indicators in an industrial manufacturing process. More recently, \citet{caiazzo2026digital} developed a digital-model-driven DCA for the MJSSP, combining mathematical optimization for machine assignment with local sequencing decisions. This architecture allows incoming production orders to be managed without recomputing the entire production schedule.
While these approaches address the allocation and sequencing of production operations, the introduction of transportation resources adds further decision-making requirements to the scheduling problem.
\citet{berterottiere2024flexible} extended the FJSP by explicitly considering a fleet of vehicles responsible for moving parts between machines, considering temporal constraints between processing and transportation operations. The relationship between production performance and transportation efficiency has been further investigated in \citet{berterottiere2026minimizing}, where the authors consider the simultaneous minimization of makespan and total vehicle travel time.
Transportation constraints have also been investigated in centralized dynamic manufacturing environments through multi-agent reinforcement learning \citep{zhang2024dynamic}, enabling machine and job agents to cooperate while accounting for inter-machine transportation times. Hybrid optimization approaches have also been explored in \citet{mouldi2024integrated}, where a centralized genetic algorithm is combined with dispatching rules to address production scheduling in the presence of multiple AVs.
Although task allocation determines which AVs will execute the transportation request, the physical execution requires collision-free coordination within a shared environment. This problem is commonly addressed through multi-agent path finding (MAPF). Among MAPF algorithms, Conflict-Based Search (CBS) \citep{sharon2015conflict} resolves conflicts by introducing constraints on individual agent paths. More recently, \citet{combrink2025prioritized} addressed continuous-time lifelong MAPF, combining dynamic task allocation with collision-free path planning.
The connection between production scheduling, task allocation, and Avs navigation has motivated the development of integrated manufacturing control frameworks.
\citet{sanogo2023multi} employed a simulation framework to evaluate production schedules while accounting for collisions and deadlocks between transportation vehicles. 
From an optimization-based perspective, \citet{amirteimoori2023parallel} developed a parallel decomposition-based heuristic to simultaneously schedule production jobs and automated guided vehicles (AGVs) while considering conflict-free routing.
The influence of transportation system characteristics was further investigated by \citet{sanogo2026transitioning}, who compared different vehicle technologies and fleet configurations through multi-agent simulation.
A global optimization approach was also adopted by \citet{he2026deadlock}, who addressed integrated production scheduling and vehicles routing through a decomposition-based method incorporating deadlock-avoidance constraints.
Although these contributions address the integration of production and transportation activities, the use of a distributed production approach still represents an innovative ongoing study compared with the global optimization of integrated schedules.
In this context, the present work extends the DCA proposed by \citet{caiazzo2026digital} by incorporating transportation requirements into machine assignment decisions within a distributed production control approach.

\section{Methodology}
\label{sec:method}

\begin{figure}[!h]
    \centering
    \includegraphics[width=0.95\linewidth]{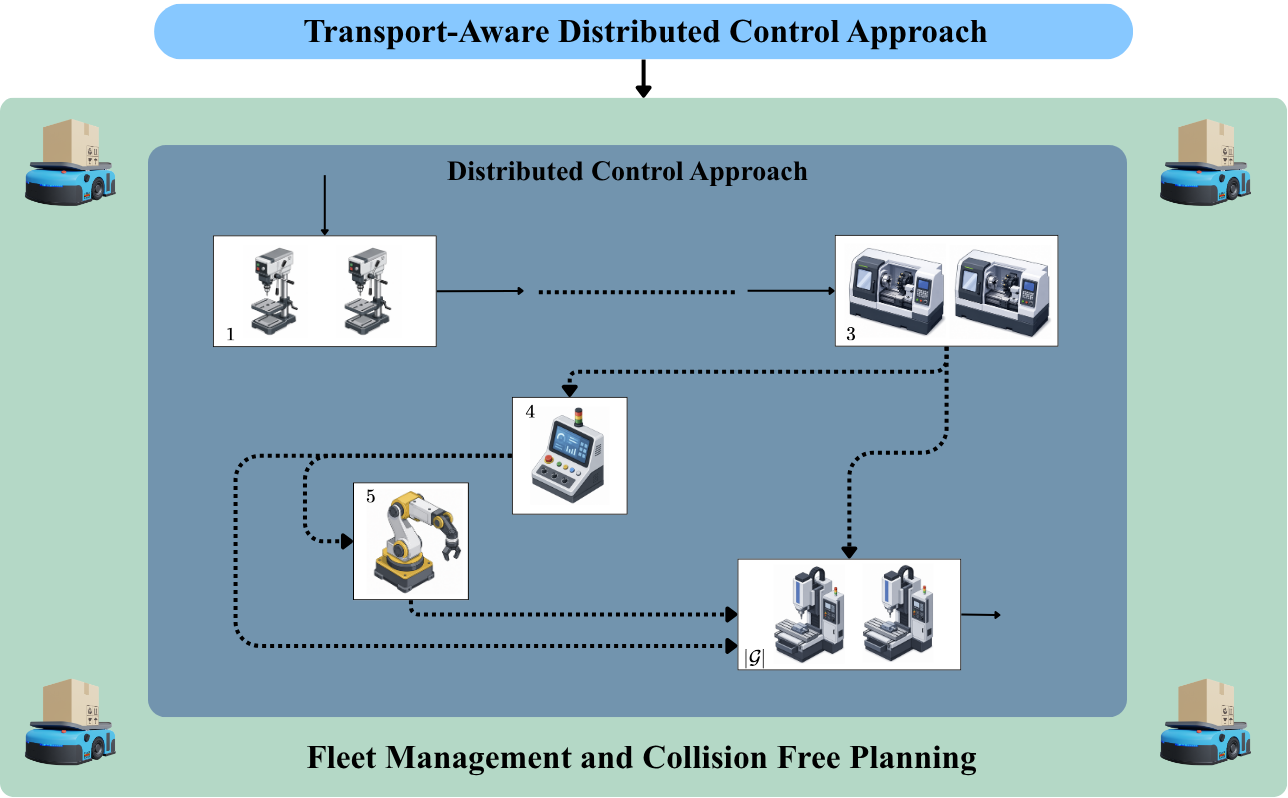}
    \caption{Overview of the proposed transport-aware distributed control approach.}
    \label{fig:methodology}
\end{figure}

The proposed architecture couples three layers: (i) the DCA, which assigns every operation of an incoming order to a machine of its technological group; (ii) a fleet manager, which turns every movement of a part between two stations into a transport job and allocates it to a AV; and (iii) AOC-CBS, which computes collision-free trajectories for the whole fleet. The three layers are evaluated in closed loop through a digital model (DM) of the plant. An overview of the  solution can be found in Figure \ref{fig:methodology}.

\subsection{Plant model with Autonomous Vehicles}
\label{sec:plant}
\begin{figure*}[!t]
\begin{center}
\includegraphics[width=0.77\textwidth]{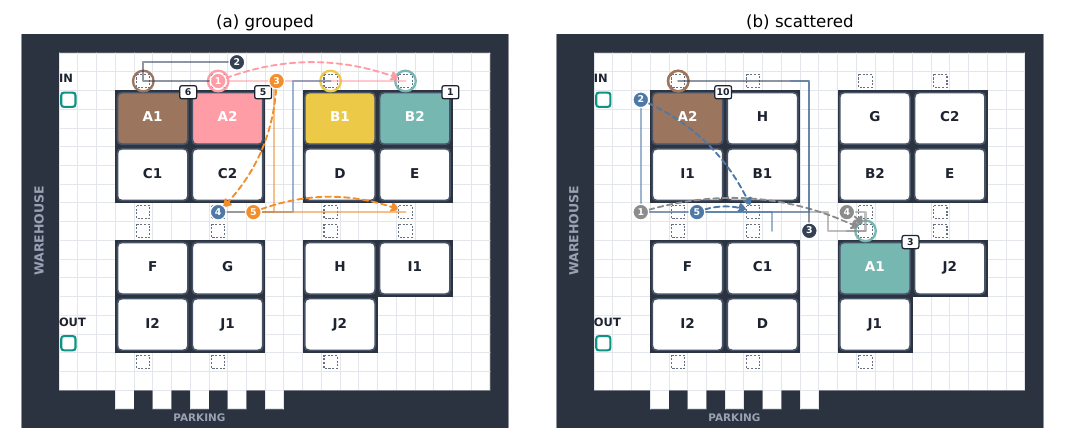}
\caption{Factory hall for the Half Panel Assembly case with (a) grouped and (b) scattered machine placement: snapshots of a closed-loop run with DCA-TA and 5 vehicles planned by AOC-CBS. Machines are filled with the color of the part type they process, and tags give their queue length; dashed squares are the machines' docks. Numbered dots are vehicles, colored by the part they carry, with a dashed arrow to its destination and a solid line along the collision-free path planned for the next 15\,s; rings mark parts waiting for pickup.}
\label{fig:layout}
\end{center}
\end{figure*}

As in \cite{caiazzo2026digital}, the plant consists of a set of machine groups $\mathcal{G}$; group $g$ contains a set $\mathcal{M}_g$ of identical machines. Each part type follows a route of operations, operation $k$ of part $p$ requiring processing time $\delta_{pk}$ on any machine of group $g_{pk}$. Orders arrive over time as batches $\mathcal{P}_b$ of parts. Every machine has its own queue, sorted by total work content (TWK, largest first); finished parts wait in an unbounded output buffer, so a machine is never blocked by transport.\\
Unlike \cite{caiazzo2026digital}, parts do not move instantaneously. A part is released at the input warehouse (IN), visits its assigned machines and leaves through the output warehouse (OUT); each of these moves is a pickup-and-delivery job between the docks of two stations, served by one of $R$ vehicles. A part enters the queue of its next machine only when the AVs delivers it. Since processing times are deterministic, the transport job is announced when the operation \emph{starts}, with an earliest pickup time equal to the end of the operation, so that an AV can reach the machine before the part is finished.\\
The shop floor is a $31\times21$\,m factory hall discretized into a 4-connected grid of 1\,m cells (Fig.~\ref{fig:layout}); the warehouse with the IN and OUT docks is on one side, machines are in back-to-back rows with a dock cell on the aisle, and there are also parking stalls for the vehicles. Vehicles are circular agents traveling at 1\,m/s; loading and unloading take 2\,s each. Two placements of the machines are considered: \emph{grouped}, where machines are placed in group order, row by row, so that the machines of most groups stand side by side, and \emph{scattered}, where the machine positions are randomly shuffled.

\subsection{Distributed Control Approach}
\label{sec:dca}
In the DCA of \cite{caiazzo2026digital}, each group solves its own assignment problem~\eqref{eq:milp1} when a batch is released. With $J_g$ the operations (jobs) of the batch that belong to group $g$, $x_{jm}=1$ if job $j$ is assigned to machine $m$, $u_m=1$ if machine $m$ is used and $d_m$ its known downtime:
\begin{equation}\label{eq:milp1}
\begin{array}{@{}l@{\;\;}l@{\quad}l@{}}
\text{Min} & C_g & \\[2pt]
\text{s.t.} & \sum_{m\in\mathcal{M}_g} x_{jm} = 1 & \forall j\in J_g \\[2pt]
 & \sum_{j\in J_g} \delta_j x_{jm} + d_m u_m \le C_g & \forall m\in\mathcal{M}_g \\[2pt]
 & \sum_{j\in J_g} x_{jm} \le |J_g|\, u_m & \forall m\in\mathcal{M}_g \\[2pt]
 & x_{jm},\, u_m \in \{0,1\} & \forall j,\ m
\end{array}
\end{equation}
Each group balances only the work of the current batch, and the problem does not consider the machines' locations.

\subsection{Transport-aware DCA}
\label{sec:dcata}
We extend \eqref{eq:milp1} in two directions: the machines' current state and the AVs travel implied by the assignment. When batch $b$ is released at time $t_b$, the DM provides, for every machine, the work still ahead of it $L_m(t_b)$ (remaining processing, queued work, parts on their way, residual downtime). Let $s_{p,0}=\mathrm{IN}$, $s_{p,K_p+1}=\mathrm{OUT}$ and $s_{pk}$ the machine assigned to operation $k$, and let $\tau(a,b)$ be the empty-floor travel time between the docks of stations $a$ and $b$, computed on the grid. The batch problem is
\begin{equation}\label{eq:dcata}
\begin{array}{@{}l@{\;\;}l@{\quad}l@{}}
\text{Min} & \multicolumn{2}{l}{\sum_{g\in\mathcal{G}} C_g + \lambda \sum_{p\in\mathcal{P}_b}\sum_{k=0}^{K_p} \tau\!\left(s_{pk}, s_{p,k+1}\right)} \\[2pt]
\text{s.t.} & \sum_{m\in\mathcal{M}_{g_{pk}}} x_{pkm} = 1 & \forall p\in\mathcal{P}_b,\ k \\[2pt]
 & L_m(t_b) + \sum_{(p,k)\in J_g} \delta_{pk}\, x_{pkm} \le C_g & \forall g,\ m\in\mathcal{M}_g \\[2pt]
 & x_{pkm} \in \{0,1\} & \forall p,\ k,\ m
\end{array}
\end{equation}
where the travel term is linearized with auxiliary variables $y_{pk,ab}\ge x_{pka}+x_{p,k+1,b}-1$ for consecutive operations whose groups both have alternative machines. The weight $\lambda$ trades machine balance against vehicle workload ($\lambda=4$ in the experiments). With $\lambda=0$ and $L_m=0$, \eqref{eq:dcata} reduces to~\eqref{eq:milp1} for every group; the coupling introduced by the travel term is what turns the per-group decision into a batch-level one. The problem remains small (one batch at a time) and is solved in about 0.1\,s.

\subsection{Fleet management and collision-free planning}
\label{sec:fleet}
Transport jobs enter a pool. A dispatcher considers them in order of earliest pickup time and assigns each one to the idle vehicle that can reach the pickup dock first; to avoid vehicles waiting idle at machines, a job is assigned only when that vehicle would arrive at most 10\,s before the part is ready. Each vehicle carries one part at a time.\\
Every assignment triggers a joint replan of the fleet with AOC-CBS
\citep{combrink2026aoc}, a conflict-based search planner for agents with continuous-time actions and physical extent.
Since vehicles are moving when a new job arrives, each vehicle is cut at its \emph{commit point} -- the end of the move or of the pickup/drop service it is executing -- and the actions up to that point are kept fixed. From the commit points, all vehicles are replanned together through their remaining pickup and drop tasks (vertex tasks with a duration and an earliest start) and back to their parking stalls. AOC-CBS was extended to accept per-vehicle start times and committed prefixes. The new plan updates the delivery times of all undelivered jobs, which are fed back to the DM as delivery events. A soft time limit of 1\,s per replan is used, after which the best collision-free solution found is executed; if none has been found yet, the search continues up to a hard limit of 120\,s, after which the run is aborted.

\subsection{Compared policies}
\label{sec:policies}
All policies except offline CP-SAT decide online, knowing only the orders released so far.
\begin{itemize}
  \item \textbf{DCA}: problem~\eqref{eq:milp1} per group and batch, TWK queues \citep{caiazzo2026digital};
  \item \textbf{DCA-TA}: the transport-aware batch problem~\eqref{eq:dcata}, TWK queues;
  \item \textbf{ETA}: online greedy rule, TWK queues; when the transport to the next group is announced, the part is sent to the machine where it would finish first, accounting for travel time and work ahead;
  \item \textbf{Random}: uniformly random machine, TWK queues; it differs from DCA only in the assignment;
  \item \textbf{Rolling CP-SAT}: centralized online baseline; at every order arrival, all open work is replanned with OR-Tools CP-SAT (minimum total completion time, 2\,s per replan; running operations and parts already sent to a machine are fixed), and the planned start times are used as queue priorities;
  \item \textbf{Offline CP-SAT}: centralized baseline reference that knows all orders in advance (lexicographic optimization of makespan first, then total completion time; 60\,s limit), used in the fixed-workload experiment only. 
  The resulting assignment and machine sequences are executed in the DM.
\end{itemize}
With transport, both CP-SAT models add travel plus handling times as delays between consecutive operations, assuming that a vehicle is always available.

\section{Results}
\label{sec:results}


In this section we outline the experiments performed; we tested two different scenarios for job release. In the \emph{fixed-workload} experiment, a given set of orders is processed to completion and the policies are compared by makespan; in the \emph{continuous-flow} experiment, orders arrive for one hour at a rate above the plant's capacity and the policies are compared by throughput. Two instances are used. \emph{Half Panel Assembly} is the literature case study of \cite{caiazzo2026digital}: 10 part types, 10 groups and 15 machines (groups A, B, C, I, J have two machines), with processing times scaled to 10--90\,s; the workload is to release 20 parts at $t=0$ and 30 at $t=300$\,s. \emph{FT10-flex} is Fisher and Thompson's ft10 job shop made flexible by duplicating its three most loaded machines (13 machines in total); 20 orders arrive as a Poisson stream (mean inter-arrival 60\,s), each of one random part type in quantity 1--3. In the fixed-workload experiment, each instance is run without transport (the original DM) and with $R\in\{1,2,3,5,8\}$ vehicles, on the grouped and the scattered layout, with 5 repetitions: on FT10-flex each repetition is a different order stream, on Half Panel Assembly the workload is fixed and repetitions differ only through the time-limited searches of AOC-CBS and CP-SAT. Machine breakdowns are not considered ($d_m=0$). In all 720 runs the vehicles' paths are planned by AOC-CBS; each run uses a single core. Performance is measured by makespan, mean flowtime, total vehicle travel and computation time. All experiments are run on an Intel i7-7700K 4.20\,GHz with 32\,GB of RAM, running Ubuntu 24.04.5 LTS \footnote{The code is available at https://github.com/Chalmers-Control-Automation-Mechatronics/MultiJSP}.
In 25 runs ($3.5\%$) AOC-CBS did not find a collision-free plan within the 120\,s hard limit at some replan, and the run was aborted.

\begin{table}[t]
\centering
\caption{Makespan [s] of DCA and DCA-TA ($\lambda=4$), and mean relative change $\Delta$ [\%] of DCA-TA over paired runs, grouped (G) and scattered (S) layouts; TA: DCA-TA. FT10-flex: 5 order streams. $^\dagger$2--4 of 5 runs completed.}
\label{tab:sweep}
\setlength{\tabcolsep}{2pt}
\begin{tabular}{@{}r|rrr|rrr|rr@{}}
\toprule
 & \multicolumn{3}{c|}{Half Panel Assembly G}
 & \multicolumn{3}{c|}{Half Panel Assembly S}
 & \multicolumn{2}{c}{FT10-flex $\Delta$} \\
$R$ & DCA & TA & $\Delta$ & DCA & TA & $\Delta$ & G & S \\
\midrule
1 & 8860 & 8384 & $-5.4$ & 10800 & 9584 & $-11.3$ & $-4.6$ & $-2.8$ \\
2 & 4576 & 4536 & $-0.9$ & 5358 & 4873 & $-9.1$ & $-4.8$ & $-3.0$ \\
3 & 3218 & 3102 & $-3.6$ & 3636 & 3339 & $-8.2$ & $-5.3$ & $-2.4$ \\
5 & 2296 & 2225 & $-3.1$ & 2403 & 2208 & $-8.1$ & $-2.0$ & $-0.8$ \\
8 & 1878$^\dagger$ & 1904$^\dagger$ & $+1.1$ & 1890 & 2019$^\dagger$ & $+6.5$ & $-1.3^\dagger$ & $+0.4$ \\
none & 1610 & 1610 & $0.0$ & 1610 & 1610 & $0.0$ & $-1.8$ & $-1.8$ \\
\bottomrule
\end{tabular}
\end{table}

{\textbf{Effect of fleet size:}}
The makespans of DCA and DCA-TA are reported in Table~\ref{tab:sweep}.
Transport capacity dominates performance: with one AV the Half Panel Assembly makespan is 5.5 times that of the plant without transport, and a finished part waits on average about 1000\,s for its pickup. The makespan decreases roughly in inverse proportion to $R$, but with 8 vehicles it is still 17\% above the transport-free value (pickup wait about 45\,s), as vehicles increasingly delay each other in the aisles.
In a run of the same experiment with shortest paths that ignore the other vehicles, the Half Panel Assembly makespan is 4--9\% lower for $R\ge3$. As long as the fleet is the bottleneck, the main contribution of a good assignment is to reduce the work given to the vehicles.
DCA-TA reduces the makespan whenever the fleet is scarce ($R\le5$): by 1--5\% on the grouped layout, consistently across all repetitions. The gain comes from shorter routes: on Half Panel Assembly with one vehicle, total vehicle travel drops from 7466 to 6990\,s. With 8 vehicles the advantage disappears ($+1.1\%$ and $+6.5\%$ on Half Panel Assembly); transport is no longer the bottleneck, and the travel term assigns consecutive operations onto nearby machines at the expense of balancing the groups.

{\textbf{Effect of the layout:}}
Scattering the machines penalizes the original DCA, whose assignment ignores distances: with one vehicle its makespan on Half Panel Assembly grows by 22\% with respect to the grouped layout, against 14\% for DCA-TA. On the scattered layout DCA-TA reduces the makespan by 8--11\% for $R\le5$ and the total vehicle travel by 10--13\%. On FT10-flex the layout matters less (gains of up to 3\% on the scattered layout), because only 3 of its 10 groups offer alternative machines, which limits the routes the assignment can shorten. Transport-related information is therefore most valuable when (i) the fleet is the bottleneck, (ii) the alternative machines of a group are far apart, and (iii) many groups offer alternatives.

{\textbf{Comparison with other policies:}}
The distributed policies are compared with rolling and offline CP-SAT in Table~\ref{tab:cpsat}.
Without transport, offline CP-SAT improves the makespan by 11\% on Half Panel Assembly (1440\,s, proven optimal) and by about 20\% on FT10-flex. With vehicles, however, the offline CP-SAT schedule -- which assumes an AV is always available -- loses most of its advantage. On Half Panel Assembly it is within $\pm2\%$ of DCA and 2--5\% worse than DCA-TA for $R\le5$, since the planned sequences force machines to wait for parts delayed by the fleet. On FT10-flex offline CP-SAT keeps a clear advantage when the fleet is large (12--17\% better than DCA-TA for $R\ge5$); it ties with DCA-TA for $R=3$ and is about 4\% worse for $R\le2$. 
As for rolling CP-SAT, on FT10-flex, whose orders are small and frequent, it is the best online policy without transport and with $R\ge5$ (about 6\% below DCA-TA), and within 3\% of DCA-TA with fewer vehicles. On Half Panel Assembly, where only two batches are replanned, it is 4--9\% worse than DCA-TA with 1--5 vehicles, as it minimizes total completion time rather than makespan. Each of its decisions takes about 2\,s, against about 0.1\,s for DCA and DCA-TA.\\
On Half Panel Assembly, DCA is 1--4\% better than Random with up to 3 vehicles and without transport; with more vehicles the difference is within the run-to-run variation. On FT10-flex, Random is about 1\% better than DCA: its orders contain only 1--3 parts of one type, so~\eqref{eq:milp1} has many equally good solutions, and without memory of earlier batches it breaks ties always in favor of the same machine of a duplicated group. The queue rule matters more than the assignment here: with FIFO instead of TWK queues, Random improves the FT10-flex makespan without transport from 3401 to 3255\,s. DCA-TA is not affected by this bias, since its load term $L_m(t_b)$ accounts for the work already assigned, and it outperforms Random in all grouped configurations except those with 8 vehicles.

\begin{table}[t]
\begin{center}
\caption{Makespan [s] of the distributed policies, rolling CP-SAT and the executed offline CP-SAT schedule (grouped layout). $^\dagger$2--4 of 5 runs completed.}
\label{tab:cpsat}
\setlength{\tabcolsep}{2.2pt}
\begin{tabular}{l|r|rrrrrr}
\toprule
 & $R$ & DCA & DCA-TA & ETA & Random & Rolling & Offline \\
\midrule
\shortstack[l]{Half Panel\\Assembly}
      & none & 1610 & 1610 & 1630 & 1660 & 1630 & \textbf{1440} \\
      & 3 & 3218 & \textbf{3102} & 3228 & 3260 & 3385 & 3170 \\
      & 8 & 1878$^\dagger$ & 1904$^\dagger$ & 1869$^\dagger$ & \textbf{1865}$^\dagger$ & 2213$^\dagger$ & 1876$^\dagger$ \\
\midrule
FT10-flex & none & 3444 & 3378 & 3374 & 3401 & 3177 & \textbf{2772} \\
      & 3 & 4685 & \textbf{4438} & 4545 & 4574 & 4494 & \textbf{4438} \\
      & 8 & 3744$^\dagger$ & 3626 & 3398$^\dagger$ & 3593 & 3393 & \textbf{3019} \\
\bottomrule
\end{tabular}
\end{center}
\end{table}

{\textbf{Continuous-flow experiment:}}\label{sec:flow}
In the continuous-flow experiment, orders are generated as a one-hour Poisson stream at 110\% of the plant's bottleneck capacity, so that the plant never runs out of work, and throughput is measured after a 20-minute warm-up. Each instance is run without transport and with $R\in\{3,5,8\}$ vehicles on the grouped layout, for 5 order streams (200 runs in total), with the same AOC-CBS settings as in the fixed-workload experiment. To keep the stream from flooding the plant, the dispatcher serves the transports of parts already in the plant before fetching new parts from IN. Since the order stream is not known in advance, offline CP-SAT is not used.
Nine of the 200 runs (4.5\%) failed, 6 of them on Half Panel Assembly with 8 vehicles. Without transport, Half Panel Assembly produces about 118 parts/h and FT10-flex about 47 parts/h under the distributed policies. With 3, 5 and 8 vehicles, Half Panel Assembly reaches about 52, 82 and 113 parts/h: the fleet limits throughput up to 5 vehicles, and 8 vehicles recover 96\% of the transport-free rate, more than in the fixed-workload experiment, where parts released together in a batch overload the fleet. FT10-flex saturates from 5 vehicles. The distributed policies differ by at most 4 parts/h, within the variation between order streams; the benefit of DCA-TA appears in the mean flowtime, 3--6\% lower than DCA's with 3--5 vehicles. Rolling CP-SAT attains the highest throughput on FT10-flex (3--8 parts/h above DCA without transport and with 5--8 vehicles) and is on par on Half Panel Assembly, at about 2\,s per decision against less than 0.1\,s.

\section{Conclusion}
The adoption of mobile vehicles in flexible manufacturing systems introduces new challenges in production scheduling, where the allocation of production resources needs to account for the requirements and availability of transportation resources.
In this context, this work extends a digital-model-driven DCA for the MJSSP to manufacturing systems with AVs material handling. A transport-aware DCA has been proposed to account for both machine workloads and transportation requirements. The approach has been integrated with a collision-free path planning algorithm based on AOC-CBS within a closed-loop DM.
The comparison with different policies under fixed-workload and continuous-flow scenarios highlights the influence of fleet size and machine layout on the system performance. In particular, DCA-TA achieves makespan reductions of up to 11\% compared with the original DCA, with the most relevant improvements observed when transportation resources represent the system bottleneck and alternative machines are scattered. Furthermore, DCA-TA maintains a low computational burden compared with the centralized rolling optimization approach.
Future research will focus on extending machine assignment and sequencing strategies, investigating the individual impact of workload and transportation, and developing adaptive mechanisms to balance production and transportation requirements according to the current system state.
Further investigations could address the impact of vehicle congestion, machine breakdowns, and computational constraints, as well as the scalability of the proposed architecture in larger and more complex manufacturing systems.



\bibliography{ifacconf}

\end{document}